\documentclass[11pt,a4paper]{article}

\usepackage[margin=1in]{geometry}
\usepackage[T1]{fontenc}
\usepackage[utf8]{inputenc}
\usepackage{lmodern}
\usepackage{microtype}
\usepackage{amsmath,amssymb}
\usepackage{booktabs}
\usepackage{tabularx}
\usepackage{array}
\usepackage{enumitem}
\usepackage[authoryear,round]{natbib}
\usepackage{xcolor}
\usepackage{authblk}
\usepackage{hyperref}
\usepackage[nameinlink,capitalise]{cleveref}

\hypersetup{
    colorlinks=true,
    linkcolor=blue!60!black,
    citecolor=blue!60!black,
    urlcolor=blue!60!black,
    pdftitle={Algorithmic Platforms as Adaptive Agents in Social Systems},
    pdfauthor={Sumit Mukherjee and António Fonseca}
}

\newcolumntype{Y}{>{\raggedright\arraybackslash}X}

\title{Algorithmic Platforms as Adaptive Agents in Social Systems:\\
An LLM-Assisted Structured Review to Inform Agent-Based Simulation of Social
Media Recommendation}

\author[1]{Sumit Mukherjee\thanks{Corresponding author: sumitmukherjee4329@kgpian.iitkgp.ac.in}}
\author[2]{António Fonseca}

\affil[1]{Indian Institute of Technology Kharagpur, Kharagpur, India}
\affil[2]{ISCTE Lisbon University Institute, Lisbon, Portugal}

\date{}

\begin{document}

\maketitle

\begin{abstract}
Social-media feeds are produced by recommender systems that learn from the
behaviour they help to shape, so the effects of a feed algorithm cannot be read
off from short experiments or from models that treat the algorithm as a fixed
filter. Agent-based models (ABMs) can represent this coupling, but the
literature that informs them is divided between opinion-dynamics models with
stylised algorithms and recommender-system simulators with simple users. As
preparatory work for an ABM of the interaction between social-media users and
platforms, we review $41$ papers retrieved from Web of Science and Scopus at
the intersection of recommender systems, social media, simulation and agents.
Information was extracted from each paper with a large language model (LLM)
and checked by hand against the full texts. We organise the corpus into five
themes and record how the models use empirical data; of the $24$ papers whose
main contribution is a simulation or opinion-dynamics model, $11$ rely on
synthetic data alone. We also propose a four-stage abstraction of platform
curation, consisting of candidate retrieval, relevance scoring, diversity
re-ranking and policy filtering, grounded in published descriptions of
industrial recommenders. None of the reviewed models combines all four
stages, and most reduce curation to a single ranking or selection rule. The
review closes with five gaps, the design guidelines they suggested, and an
account of how those guidelines were revised when the companion model was
built.

\end{abstract}

\section{Introduction}
\label{sec:intro}

Most of what a user sees on a large social-media platform is selected by a
recommender system. The system scores candidate posts with models trained on
logged behaviour, such as likes, comments, shares, dwell time and hides, and
the posts it ranks highly attract the behaviour that trains the next round of
scoring \citep{covington2016,meta2024ranking,twitter2023}. Exposure is
therefore endogenous: what users see depends on what they did, and what they
do depends on what they were shown. Recommender-systems research has shown
that feedback loops of this kind can homogenise users, amplify their initial
preferences and concentrate attention on popular items
\citep{chaney2018,jiang2019,mansoury2020,kalimeris2021,dean2022}.

Whether these loops matter for online social networks, and for which
outcomes, is hard to establish empirically. Observational and experimental
studies on Facebook, Twitter and YouTube find that ranking changes what users
are exposed to and what they consume \citep{bakshy2015,huszar2022,guess2023}.
Experiments that alter feeds for weeks or months, however, find small or no
short-run effects on political attitudes \citep{guess2023,liu2025}, and
counterfactual bots suggest that much of what users watch reflects their own
choices rather than the recommender \citep{hosseinmardi2024}. Such studies
depend on platform cooperation, cover short horizons and cannot vary the
ranking algorithm freely. Effects that accumulate over long periods, that run
through the platform's learning from many users at once, or that depend on
algorithm designs no platform has deployed are therefore beyond their reach.

Simulation can address these questions, but two traditions have developed
largely in parallel. Recommender-system simulators, such as RecSim
\citep{ie2019}, T-RECS \citep{lucherini2021}, RECOSIM
\citep{zhang2025recosim} and frameworks for algorithmic drift and systemic
feedback \citep{coppolillo2025,barlacchi2025}, represent the algorithm in
detail, while the users they serve usually have simple or fixed preferences.
Opinion-dynamics ABMs of social media, among them bounded-confidence models
with algorithmic bias \citep{sirbu2019,perra2019,valensise2023} and models of
filter bubbles and engagement optimisation
\citep{geschke2019,keijzer2024,chavalarias2024}, give careful attention to
social influence and cognitive biases, yet most of them reduce the algorithm
to a filter that selects content close to an agent's true opinion.
Agent-based modelling is well placed to join the two. It treats heterogeneous
users and an adaptive platform as interacting components, so that
macro-level patterns such as segregation or exposure concentration emerge
from micro-level rules, and it allows the same simulated population to be
served alternative feeds, a comparison that no field experiment can make.

This review was carried out in mid-2026 as preparatory work for the
implementation and analysis of an ABM of the dynamics of the interaction
between social-media users and social-media platforms
\citep{mukherjee2026abm}. Its aim was to map what existing simulations
represent, how they are validated and where they depart from the way deployed
platforms curate feeds, and to translate that map into design guidelines.
\Cref{sec:corpus} describes the corpus of $41$ papers and the LLM-assisted
extraction, and \cref{sec:clusters} summarises the five thematic clusters.
\Cref{sec:themes} discusses themes that cut across the clusters, including a
four-stage abstraction of platform curation that we propose as a reference
for simulation design and an assessment of how the reviewed models represent
each stage. \Cref{sec:gaps} sets out five gaps and \cref{sec:design} the
guidelines derived from them. Because the guidelines were written before the
companion model existed, \cref{sec:implementation} reports which of them were
adopted and which were revised, and why. \Cref{sec:conclusion} concludes, and
\cref{app:pipeline,app:corpus} describe the extraction pipeline and list the
corpus.

\section{Corpus and review method}
\label{sec:corpus}

The corpus was drawn from a search of Web of Science and Scopus carried out
in July 2026 with the query \texttt{(recommender OR algorithm) AND "social
media" AND simulation AND agent}. It comprises $41$
papers published between 2018 and 2026 (by year of the version of record),
which are listed in \cref{app:corpus}. Because
the query requires all four terms, the corpus favours simulation studies and
recent work, and it omits some relevant lines of research, such as studies of
recommender feedback loops that do not mention social media. Where such work
is needed it is cited separately, and it is excluded from all corpus counts.

Each paper's text was sent to the Gemini API with a fixed schema of eighteen
fields covering the paper type, the ABM (framework, agents, network,
empirical validation), the opinion-dynamics model, the recommender algorithm
and feedback loop, the social phenomena studied, key findings, stated gaps
and datasets (\cref{app:pipeline}); a second call proposed thematic clusters
and a draft synthesis. We then checked every bibliographic record against
Crossref and each paper's first page, and every statement this review makes
about a corpus paper against the paper's text. These checks also led us to
reassign several papers between clusters (\cref{sec:clusters}). The
counts in \cref{tab:corpus} are nevertheless the LLM's codes. Since these
codes are coarse and some categories overlap, the table is best read as a
profile of the corpus rather than as a set of precise measurements; the
validation counts in \cref{sec:validation}, by contrast, were recoded by hand.

\begin{table}[t]
\centering
\small
\caption{Profile of the corpus ($n=41$), as coded by the LLM extraction.
Phenomena are multi-label; all other dimensions assign one code per paper.}
\label{tab:corpus}
\begin{tabular}{@{}lr@{\hspace{2.5em}}lr@{}}
\toprule
\multicolumn{2}{@{}l}{\textit{Paper type}} & \multicolumn{2}{l@{}}{\textit{Recommender algorithm}} \\
ABM / simulation & 17 & Engagement-based feed ranking & 19 \\
Survey or systematic review & 9 & Not specified & 9 \\
Opinion-dynamics model & 4 & Hybrid & 7 \\
Recommender-systems review & 4 & Collaborative filtering & 3 \\
Empirical study & 3 & Link recommendation & 2 \\
Theoretical framework & 2 & Knowledge-graph based & 1 \\
Mixed methods & 2 & & \\
\midrule
\multicolumn{2}{@{}l}{\textit{Opinion-dynamics model}} & \multicolumn{2}{l@{}}{\textit{Feedback loop modelled}} \\
None & 19 & None & 13 \\
Custom & 12 & Echo-chamber formation & 8 \\
Bounded confidence & 7 & Engagement maximisation & 8 \\
Reinforcement-learning based & 2 & Filter bubble & 7 \\
Deffuant (explicit) & 1 & Misinformation spread & 3 \\
 & & Radicalisation & 1 \\
 & & Spiral of silence & 1 \\
\midrule
\multicolumn{2}{@{}l}{\textit{Simulation software}} & \multicolumn{2}{l@{}}{\textit{Phenomena studied (multi-label)}} \\
Custom code & 21 & Polarisation & 29 \\
None & 17 & Homophily & 27 \\
NetLogo & 3 & Echo chambers & 24 \\
 & & Filter bubbles & 20 \\
 & & Misinformation & 18 \\
 & & Gatekeeping & 6 \\
 & & Radicalisation; social learning; & \\
 & & \quad algorithmic literacy (each) & 5 \\
 & & Affective polarisation & 3 \\
 & & Spiral of silence & 2 \\
\bottomrule
\end{tabular}
\end{table}

Simulation studies form the largest group in the corpus, followed by reviews.
Engagement-based feed ranking is the most common algorithm family, and
polarisation, homophily, echo chambers and filter bubbles dominate the
phenomena studied. None of the modelling papers uses Mesa \citep{kazil2020},
the Python framework adopted for the companion model; most rely on custom
code, and three use NetLogo. Since this profile reflects the search query as
much as the field, the gaps in \cref{sec:gaps} are stated as features of this
corpus rather than of the literature as a whole.

\section{Thematic clusters}
\label{sec:clusters}

The LLM proposed five clusters. We kept its five themes but reassigned papers
whose placement did not match their main contribution and renamed the
clusters to fit; \cref{tab:clusters} gives the final assignment.

\begin{table}[t]
\centering
\small
\caption{Thematic clusters (final assignment after manual revision).}
\label{tab:clusters}
\begin{tabularx}{\textwidth}{@{}lYr@{}}
\toprule
& Cluster & Papers \\
\midrule
1 & Algorithmic curation, feedback loops and polarisation & 11 \\
2 & Simulation frameworks and the representation of platforms & 8 \\
3 & Reviews of algorithmic gatekeeping, literacy and filter bubbles & 7 \\
4 & Empirical and experimental evidence & 4 \\
5 & Theoretical foundations: opinion dynamics, recommender systems and exposure fairness & 11 \\
\midrule
& Total & 41 \\
\bottomrule
\end{tabularx}
\end{table}

\subsection{Algorithmic curation, feedback loops and polarisation}
\label{sec:c1}

\citet{geschke2019} formalise a triple-filter-bubble framework in which
information is filtered at the individual, social and technological levels.
In their ABM, echo chambers emerge from confirmation bias alone when
information propagates centrally, and adding social and technological filters
yields more distinct and less connected echo chambers. Like the other papers
in this cluster, they ask whether a feedback loop between curation and users
fragments or polarises a population. \citet{valensise2023} develop an
opinion-dynamics model whose algorithmic and cognitive biases are governed by
an interaction radius, an opinion shift and a discount, and fit it to opinion
distributions from Facebook, Twitter, Gab and Reddit using the Jensen-Shannon
divergence. No single model fits all four platforms, and the best-fitting
strength of the algorithmic effect differs between them.
\citet{chavalarias2024} model the entanglement between recommender systems,
opinion dynamics and cognitive biases, calibrated on a longitudinal database
of tweets by political activists. In their simulations, recommenders that
maximise engagement alone polarise the opinion landscape, concentrate social
power in the most toxic users and raise users' exposure to negative content,
by up to $300\%$ for some users.

A recommender can also matter through whom it connects, not only through what
it shows. \citet{santos2021} show that link recommendation based on
structural similarity, which connects users who share many neighbours,
produces network topologies prone to opinion polarisation even without
opinion-based rewiring, whereas connecting structurally dissimilar users can
moderate opinions. \citet{chuecadelcerro2024} model national-identity
dynamics on a multilayer network grounded in the Catalan secessionist
movement and find that homophilous initial networks produce more polarisation
than random ones, an effect that selective filtering by social-media
algorithms aggravates.

Several papers isolate how the loop operates. \citet{bagnoli2021} show that a
recommender that forwards posts to users who liked the sender's earlier posts
does not by itself isolate communities; communities emerge only when users'
internal states change in response to what they receive, and more strongly
when that change is slow. In \citet{pescetelli2022}, a single bot
representing $1\%$ of nodes shifts the average opinion of Bayesian agents
with little direct interaction, because it changes what the recommender
delivers to everyone else. \citet{donkers2021} distinguish epistemic echo
chambers, which create information gaps through their structure, from
ideological echo chambers, which actively exclude counter-attitudinal
information. Using an ABM in which knowledge-graph embeddings generate and
diversify recommendations, they find that the two kinds require
fundamentally different diversification strategies, so that simply widening
the topics and viewpoints recommended may not counteract an ideological echo
chamber. \citet{coppolillo2025} formalise algorithmic drift, the long-term
change in users' preferences induced by a recommender, and simulate it with
random walks whose users differ in their resistance to recommendations and
their inertia.

Two papers compare algorithm families on outcomes other than accuracy.
\citet{gausen2022} compare four newsfeed curation objectives in an ABM of
Twitter calibrated and validated on real data and find that popularity-based
and belief-based curation spread a false story further than a chronological
feed. \citet{munoz2025} simulate how popularity-based, content-based and
other classical recommenders shape networks of disinformation and legitimate
journalism accounts, and find that some approaches strengthen the cohesion and
visibility of disinformation networks.

\subsection{Simulation frameworks and the representation of platforms}
\label{sec:c2}

\citet{leger2026} propose FASOW (Flexible Agent Simulator for Open
Word-of-mouth), an architecture based on a reflective tower that lets
developers decompose a model into layers of increasing complexity, and
\citet{ferrazdearruda2025} present DOCES, a Python library that simulates a
social-network feed algorithm, user prioritisation and changes in
friendships. RECOSIM \citep{zhang2025recosim} is a simulation framework for
online communities whose recommender agent follows industrial practice
through recall, filtering and ranking stages. It is validated on Sina Weibo
and Zhihu data and used to compare random, popularity-based, social and
collaborative-filtering strategies. \citet{murdock2023} build an ABM of
Reddit interactions and community-specific moderation, validated against
Reddit data from three U.S. political events, and \citet{murdock2024} extend
it with a followership-based model of Twitter to simulate the cross-platform
spread of misinformation under different combinations of moderation.

Two papers use LLM-driven agents. \citet{orlando2026} show that the
friendship paradox and its generalised forms emerge in a generative-agent
simulation initialised from three Twitter datasets, under both content-based
and collaborative-filtering recommendation; without being instructed to,
agents preferentially follow more active or influential agents.
\citet{zheng2026} simulate the propagation of opinion about the Roe v.\ Wade
case among $50$ GPT-4o agents and compare small-world and scale-free
networks. The cluster also includes a review by \citet{jagayat2024} of
social-media simulation software for experiments with human participants
(the (Mis)information Game, the Mock Social Media Website Tool and the Truman
Platform), which offers a route to causal evidence on how recommendation and
interface design affect behaviour.

\subsection{Reviews of algorithmic gatekeeping, literacy and filter bubbles}
\label{sec:c3}

Concepts for how users perceive and respond to curation come mainly from
reviews. \citet{brady2023} argue that algorithms exploit social-learning
biases towards prestigious, ingroup, moral and emotional (PRIME) information
to sustain engagement. The result is a functional misalignment in which
PRIME information is amplified in ways that cause social misperception,
conflict and the spread of misinformation; as remedies, they propose bounded
diversification and greater transparency. \citet{oeldorfhirsch2025} review
research on algorithmic literacy, covering its definitions, development and
measurement, and set an agenda that includes its affective and behavioural
facets and a new algorithmic divide. For simulation, this work implies that
users should not be assumed to respond identically to curated content.

Two systematic reviews address filter bubbles directly. \citet{areeb2023}
review filter bubbles in recommender systems and conclude that the evidence
supports their existence; they also identify biases that contribute to them
and propose mitigation mechanisms. \citet{ahmmad2025} synthesise $30$
studies on young people and report that algorithmic systems amplify
ideological homogeneity and that young users partly understand and adapt to
their feeds, while noting that the evidence base lacks longitudinal and
non-Western studies. Gatekeeping is the subject of the remaining three
papers. \citet{potnis2025} analyse $229$ articles on the negative
consequences of information gatekeeping by algorithmic technologies,
\citet{hastuti2025} review how algorithms reshape news production and find a
shift towards engagement metrics and ``shareworthiness'', and
\citet{voinea2025} reconceptualise gatekeeping for AI-driven curation and
automated journalism, noting that adaptive algorithms create feedback loops
that shape news diversity over time.

\subsection{Empirical and experimental evidence}
\label{sec:c4}

Only four papers in the corpus report primary empirical or experimental
evidence, but they constrain much of what the simulations can claim.
\citet{liu2025} run four preregistered naturalistic experiments with nearly
$9{,}000$ participants on a YouTube-like platform, manipulating real
recommendations to create filter bubbles and rabbit holes. The manipulations
shift what participants watch but have limited effects on their opinions.
\citet{keijzer2024} estimate influence-response functions from an online
experiment and feed them back into an ABM. Under the estimated parameters,
reducing personalisation reduces rather than increases polarisation, and the
authors warn that interpolating from micro-processes to macro-predictions can
mislead without empirical calibration. \citet{karlsson2022} reverse-engineer
how a Facebook algorithm changed the composition of the news users saw in
2015 and find that algorithmic logics dominate as stories spread more widely.
Finally, \citet{pathak2023} analyse two misinformation datasets and find that
popularity-based and network-based recommenders contribute most to
misinformation diffusion.

\subsection{Theoretical foundations}
\label{sec:c5}

On the opinion-dynamics side, \citet{dong2018} review the fusion process in
opinion dynamics, including consensus models and bounded-confidence models,
and \citet{zareer2026} survey opinion dynamics in social-media networks,
covering agent-based, network, dynamic and behavioural modelling and the
challenges of model validation. \citet{douven2026} extend the
Hegselmann-Krause model with adaptive parameters, so that users become less
receptive to divergent views as their perceived peer group grows. This
adaptiveness makes the population vulnerable to fragmentation when
misinformation bots flood it, whereas a sub-population of non-adaptive,
``epistemically responsible'' agents anchors it. \citet{banisch2022} model
the spiral of silence with agents who learn from social feedback whether to
express their opinion; a cohesive minority can then silence a majority,
although strongly opinion-sorted networks can instead sustain active,
competing echo chambers. \citet{burbach2021} model opinion formation with a
latent process model informed by a survey showing that sharing is rare for
most users.

The recommender-systems papers are mostly reviews. \citet{roy2022} and
\citet{garapati2025} review recommender techniques and challenges such as
cold start and sparsity, \citet{alrashidi2023} review deep-learning
approaches to social recommendation, and \citet{tiwary2024} review
explainable recommenders built on knowledge graphs and reinforcement
learning. Two simulation studies in this cluster address who becomes visible.
\citet{ionescu2023} model the systems that allocate visibility to content
creators, recommendation and moderation together, as a single
popularity-based function, and find that small platform-side biases harm
minority creators more than viewers' homophily does. Using components of
Twitter's open-sourced recommender, \citet{akpinar2025} show that the
algorithm reduces the professional visibility of researchers from minority
groups even when engagement is independent of group identity.

\section{Cross-cutting themes}
\label{sec:themes}

\subsection{Feedback loops and fragmentation}
\label{sec:feedback}

Across the clusters, fragmentation appears as a product of coupled adaptation
rather than of filtering alone. The recommender studied by
\citet{bagnoli2021} isolates communities only when users change in response
to it, and the technological filters of \citet{geschke2019} sharpen echo
chambers that cognitive filters already produce. Influence can also travel
through the recommender's data rather than through direct contact
\citep{pescetelli2022}, and an algorithm may act on the network instead of on
content \citep{santos2021}. The empirical studies, however, separate
exposure from attitudes, since algorithms change what people see and consume
more readily than what they think \citep{liu2025}, and calibration can
reverse a model's qualitative conclusion \citep{keijzer2024}. Outcomes such
as exposure diversity, consumption, network or community segregation and
opinion polarisation should therefore be measured separately, and model
mechanisms tied to evidence wherever it exists.

\subsection{Multi-stage curation pipelines: a four-stage abstraction}
\label{sec:pipeline}

Deployed recommenders do not score every item in the corpus with a single
function. \citet{covington2016} describe YouTube's system as a candidate
generation network that narrows millions of videos to hundreds, followed by a
ranking network that scores those candidates with richer features. Social
platforms rank candidates by combining predictions of several engagement
actions \citep{meta2024ranking}, and Twitter's open-sourced ranker makes the
combination an explicit weighted sum \citep{twitter2023}. A final re-ranking
stage then adjusts the ranked list as a whole, for example for diversity or
other list-level objectives \citep{liu2022rerank}, of which maximal marginal
relevance is a classic instance \citep{carbonell1998}. Separately, integrity
systems detect content that violates platform policies and remove it or
reduce its distribution \citep{halevy2022}.

From these descriptions we abstract four stages that a simulated platform can
represent explicitly:
\begin{enumerate}[leftmargin=2em,label=\textbf{\arabic*.}]
\item \textbf{Candidate retrieval} decides which items can possibly be seen,
for example by nearest-neighbour search over user and item representations or
by collaborative filtering.
\item \textbf{Relevance scoring} decides relative prominence, by predicting
engagement and combining the predictions into a score.
\item \textbf{Diversity re-ranking} adjusts the list as a whole to reduce
redundancy, add exploration or meet diversity and fairness constraints.
\item \textbf{Policy filtering} removes or demotes content that violates
platform rules, such as misinformation or hate speech.
\end{enumerate}
The abstraction is ours. No single source, in the corpus or outside it,
prescribes these four stages, and real systems merge, split and reorder them;
integrity enforcement in particular can act before retrieval, by removal, as
well as within ranking, by demotion. We nevertheless separate four stages
because each is a distinct design lever with its own modelling question.
Retrieval bounds what any later stage can do, and scoring determines which
content is amplified. Diversity interventions usually act at the re-ranking
stage, whereas policy filtering can suppress content that would otherwise
rank highly. Since an effect generated at one stage can be offset at another,
a model that merges the stages cannot say where an observed effect
originates.

The reviewed models represent these stages separately, if at all, and rarely
together. Most implement curation as one ranking or selection rule: an
engagement-optimising recommender \citep{chavalarias2024}, alternative
curation objectives \citep{gausen2022}, or a filter on the opinions an agent
encounters \citep{valensise2023}. \citet{ionescu2023} go further and
deliberately merge recommendation and moderation into a single
visibility-allocation function. Other papers model one stage in detail, such
as moderation in \citet{murdock2023,murdock2024} and alternative
candidate-generating algorithm families in \citet{pathak2023} and
\citet{munoz2025}. The closest to a staged pipeline are RECOSIM, whose
recall, filtering and ranking stages follow industrial practice, although its
filtering removes items such as posts already recommended rather than
enforcing content policy \citep{zhang2025recosim}, and the simulation of
components of Twitter's open-sourced recommender by \citet{akpinar2025}. We
found no model in the corpus that combines learned retrieval,
engagement-based scoring, list-level diversity re-ranking and policy
filtering in one platform, and hence none that can compare interventions at
different stages within the same simulated system.

\subsection{Empirical grounding}
\label{sec:validation}

To assess how the models are tied to data, we recoded by hand the $24$ papers
whose main contribution is a simulation or opinion-dynamics model. Thirteen
use empirical data in some role, and $11$ rely on synthetic data alone. The
roles differ. Some papers fit or validate model outputs against observed
distributions or diffusion patterns
\citep{valensise2023,gausen2022,murdock2023,zhang2025recosim}, some calibrate
micro-level behaviour on experiments or surveys
\citep{keijzer2024,burbach2021}, and others use real data as initial
conditions or interaction logs \citep{coppolillo2025,orlando2026}.
\citet{valensise2023} offer a quantitative criterion for comparing simulated
and observed opinion distributions, while \citet{orlando2026} propose
validating against emergent network properties rather than individual
predictions. Validation across platforms is uncommon, with
\citet{valensise2023} and \citet{murdock2024} as exceptions, and validation
at several levels at once, covering individual engagement, diffusion, opinion
distributions and network structure, is rarer still.

\section{Gaps}
\label{sec:gaps}

The synthesis points to five gaps in this corpus.

\begin{enumerate}[leftmargin=2em,label=\textbf{\arabic*.}]
\item Models rarely separate the stages of curation, and none in the corpus
combines all four (\cref{sec:pipeline}). As a result, effects cannot be
attributed to a stage, and interventions at different stages cannot be
compared.

\item Empirical grounding is uneven. Many modelling papers use no empirical
data, and validation at several levels or across platforms is uncommon
(\cref{sec:validation}).

\item Users are less heterogeneous in the models than the evidence suggests.
Reviews of algorithm-mediated social learning and algorithmic literacy
\citep{brady2023,oeldorfhirsch2025} indicate that users differ in how they
respond to curation, whereas in the models we reviewed heterogeneity mostly
concerns opinions or confidence thresholds. Differences in resistance and
inertia towards recommendations \citep{coppolillo2025} and adaptive
receptiveness \citep{douven2026} are exceptions, and heterogeneity in how
users engage is rarely grounded in data.

\item Field experiments cover weeks or months \citep{liu2025}, and in our
reading the reviewed models seldom relate simulated steps to real time. How
feedback loops unfold over months or years of use is therefore largely
unknown.

\item Several models compare algorithm families or ranking objectives
\citep{gausen2022,chavalarias2024,pathak2023,munoz2025,zhang2025recosim},
some of them against a chronological or random baseline, and
\citet{pescetelli2022} hold the random seed fixed so that conditions differ
only in the intervention. Fewer test the interventions regulators discuss,
such as diversity requirements or limits on personalisation, and none in the
corpus compares interventions applied at different stages of the same
pipeline.
\end{enumerate}

A more general gap runs through the corpus as well: opinion-dynamics models
seldom engage with how recommenders are built, while recommender simulations
seldom ground users' behaviour in behavioural evidence.

\section{Design guidelines for the agent-based model (as proposed)}
\label{sec:design}

The guidelines in this section are those proposed before the companion model
was built; \cref{sec:implementation} describes how they
changed. The proposal was for a model in Mesa with $50$ user agents,
$5{,}000$ posts and a four-stage platform.

Drawing on \citet{coppolillo2025}, \citet{banisch2022} and \citet{brady2023},
each user would hold a continuous opinion vector and a heterogeneous
bounded-confidence threshold, to be calibrated against platform data,
together with a social-learning sensitivity governing how strongly content
shifts opinions, an algorithmic-literacy score modulating engagement with
recommended content \citep{oeldorfhirsch2025}, and an engagement propensity
separating active interaction (likes, comments, shares) from passive
consumption. Following \citet{santos2021} and \citet{ferrazdearruda2025},
users would also rewire their ties, adding users whose opinions lie within
their confidence threshold and dropping those far outside it.

A platform agent would execute the four stages at every step. It would
retrieve the $200$ posts closest to the user's opinion vector, score them by a
weighted combination of popularity and affinity in which the weight acts as a
personalisation parameter, re-rank the top $20$ for diversity by maximal
marginal relevance \citep{carbonell1998}, and remove posts above a moderation
threshold for toxicity or extremism, following the moderation mechanisms of
\citet{murdock2023,murdock2024}. The model would track opinion variance,
network modularity, inequality in the reach of posts and, in the spirit of
\citet{coppolillo2025}, a measure of drift attributable to curation rather
than peer interaction. Final opinion distributions would be compared with
survey data using the Jensen-Shannon divergence, as in
\citet{valensise2023}.

\section{From guidelines to implementation}
\label{sec:implementation}

The companion model \citep{mukherjee2026abm} kept the aims of the guidelines,
namely a platform that acts as an adaptive agent, a staged pipeline,
heterogeneous users and comparison across feeds, but changed several of the
means.

The most consequential change concerns what the platform knows. The proposed
retrieval used users' true opinion vectors, as most opinion-dynamics models
do, whereas deployed recommenders infer users' interests from logged
behaviour \citep{covington2016}. In the implemented model the platform
therefore learns about users only from their logged engagement, and users'
true state is available only as a controlled limiting case. The user state
changed as well. Users hold interests over topics rather than political
opinions with bounded confidence, so the model studies the narrowing of
interests, exposure diversity and concentration, and the separation of
interest communities, and it makes no claim about political opinion change.
Heterogeneity is represented by empirically derived types of social-network
users that differ in how they engage, rather than by an algorithmic-literacy
score, for which no calibration data were found.

The implemented platform retrieves candidates by similarity to its belief
about the user, adds further candidates by collaborative filtering, scores
them with a value model over predicted engagement actions
\citep{meta2024ranking,twitter2023}, and reserves some feed slots for
exploration outside the user's main topics. It has no policy-filtering stage,
because the model does not represent harmful content or moderation, and
stage 4 of the abstraction therefore remains future work. Nor does the model
include a follower graph or link recommendation; communities are measured
through the similarity of users' interests.

Without an opinion variable, comparison with opinion surveys no longer
applies. Engagement rates are instead calibrated to published figures, and
the model is checked against several empirical patterns. Every outcome is
reported relative to random, reverse-chronological and popularity-ranked
feeds served to the same population with the same random seed, which takes
up the counterfactual design called for in gap~5.

\section{Conclusion}
\label{sec:conclusion}

This review was undertaken to inform the design of an agent-based model of
the interaction between social-media users and platforms. Across the $41$
papers, fragmentation emerges from coupled adaptation between users and
algorithms, exposure proves easier to change than attitudes, and calibration
can reverse a model's conclusions. Compared with deployed systems, the
reviewed simulations represent the platform coarsely: none separates all the
stages of curation, and their empirical grounding is uneven. The four-stage
abstraction of retrieval, scoring, re-ranking and policy filtering offers a
common vocabulary for describing what a simulated platform does and for
locating where its effects arise. Open directions include models that combine
all four stages, validation at several levels and across platforms, user
heterogeneity grounded in data, longer horizons, and systematic comparison of
alternative feeds, including chronological feeds and diversity requirements
of the kind regulators have discussed.

\section*{Use of generative AI}
Structured information was extracted from the corpus papers with the Gemini
API (\cref{app:pipeline}). Claude (Anthropic) assisted with reference
checking and language editing. The authors directed the review and take full
responsibility for its content.

\section*{Data availability}
The structured dataset extracted from the $41$ papers, the extraction prompt
and the final cluster assignments are available from the corresponding author
on request.

\appendix

\section{LLM-assisted extraction pipeline}
\label{app:pipeline}

\begin{enumerate}[leftmargin=2em]
\item \textbf{Text extraction.} Each PDF was converted to plain text with
PyMuPDF, sorting text blocks into reading order to preserve two-column
layouts.

\item \textbf{Structured extraction.} Each text, truncated to $80{,}000$
characters, was sent to the Gemini API (Flash and Flash-Lite models of the
Gemini 3 series, temperature $0$) with a prompt that fixes a JSON schema of eighteen fields and
instructs the model to return null for anything not stated in the paper
rather than infer it. The fields cover bibliographic data; paper type; ABM
details (framework, number and types of agents, network topology, time steps,
empirical validation); opinion-dynamics model (type, opinion space,
polarisation mechanisms); recommender algorithm (family, name, feedback loop
and its type, mitigation proposed); social phenomena studied; up to four key
findings; up to three gaps stated by the authors; datasets used; relevance to
the planned simulation; and the model's confidence. Outputs were validated
against the schema.

\item \textbf{Aggregation.} The $41$ records were flattened into a table of
$31$ columns and summarised.

\item \textbf{Synthesis.} The table was sent in a second API call, which
proposed thematic clusters and a draft synthesis.

\item \textbf{Verification.} Bibliographic records and every statement about
a corpus paper were checked by hand against the sources, as described in
\cref{sec:corpus}.
\end{enumerate}

\section{Corpus}
\label{app:corpus}

\begin{table}[ht]
\centering
\small
\caption{The $41$ papers by cluster.}
\label{tab:corpuslist}
\begin{tabularx}{\textwidth}{@{}lY@{}}
\toprule
Cluster & Papers \\
\midrule
1 & \citet{valensise2023}; \citet{chavalarias2024}; \citet{santos2021};
\citet{donkers2021}; \citet{chuecadelcerro2024}; \citet{geschke2019};
\citet{bagnoli2021}; \citet{pescetelli2022}; \citet{coppolillo2025};
\citet{gausen2022}; \citet{munoz2025} \\
2 & \citet{leger2026}; \citet{ferrazdearruda2025}; \citet{zhang2025recosim};
\citet{orlando2026}; \citet{zheng2026}; \citet{murdock2023};
\citet{murdock2024}; \citet{jagayat2024} \\
3 & \citet{brady2023}; \citet{oeldorfhirsch2025}; \citet{areeb2023};
\citet{ahmmad2025}; \citet{potnis2025}; \citet{hastuti2025};
\citet{voinea2025} \\
4 & \citet{liu2025}; \citet{keijzer2024}; \citet{karlsson2022};
\citet{pathak2023} \\
5 & \citet{dong2018}; \citet{zareer2026}; \citet{douven2026};
\citet{banisch2022}; \citet{burbach2021}; \citet{roy2022};
\citet{garapati2025}; \citet{tiwary2024}; \citet{alrashidi2023};
\citet{ionescu2023}; \citet{akpinar2025} \\
\bottomrule
\end{tabularx}
\end{table}

\bibliographystyle{plainnat}
\bibliography{references}

\begin{thebibliography}{63}
\providecommand{\natexlab}[1]{#1}
\providecommand{\url}[1]{\texttt{#1}}
\expandafter\ifx\csname urlstyle\endcsname\relax
  \providecommand{\doi}[1]{doi: #1}\else
  \providecommand{\doi}{doi: \begingroup \urlstyle{rm}\Url}\fi

\bibitem[Ahmmad et~al.(2025)Ahmmad, Shahzad, Iqbal, and Latif]{ahmmad2025}
Mukhtar Ahmmad, Khurram Shahzad, Abid Iqbal, and Mujahid Latif.
\newblock Trap of social media algorithms: A systematic review of research on
  filter bubbles, echo chambers, and their impact on youth.
\newblock \emph{Societies}, 15\penalty0 (11):\penalty0 301, 2025.
\newblock \doi{10.3390/soc15110301}.

\bibitem[Akpinar and Fazelpour(2025)]{akpinar2025}
Nil-Jana Akpinar and Sina Fazelpour.
\newblock Authenticity and exclusion: a simulation study of how social media
  algorithms shape visibility in epistemic communities.
\newblock \emph{Synthese}, 206\penalty0 (4):\penalty0 205, 2025.
\newblock \doi{10.1007/s11229-025-05293-z}.

\bibitem[Alrashidi et~al.(2023)Alrashidi, Selamat, Ibrahim, and
  Krejcar]{alrashidi2023}
Muhammad Alrashidi, Ali Selamat, Roliana Ibrahim, and Ondrej Krejcar.
\newblock Social recommendation for social networks using deep learning
  approach: A systematic review, taxonomy, issues, and future directions.
\newblock \emph{IEEE Access}, 11:\penalty0 63874--63894, 2023.
\newblock \doi{10.1109/access.2023.3276988}.

\bibitem[Areeb et~al.(2023)Areeb, Nadeem, Sohail, Imam, Doctor, Himeur,
  Hussain, and Amira]{areeb2023}
Qazi~Mohammad Areeb, Mohammad Nadeem, Shahab~Saquib Sohail, Raza Imam, Faiyaz
  Doctor, Yassine Himeur, Amir Hussain, and Abbes Amira.
\newblock Filter bubbles in recommender systems: Fact or
  fallacy{\textemdash}{A} systematic review.
\newblock \emph{WIREs Data Mining and Knowledge Discovery}, 13\penalty0
  (6):\penalty0 e1512, 2023.
\newblock \doi{10.1002/widm.1512}.

\bibitem[Bagnoli et~al.(2021)Bagnoli, {de Bonfioli Cavalcabò}, Casu, and
  Guazzini]{bagnoli2021}
Franco Bagnoli, Guido {de Bonfioli Cavalcabò}, Banedetto Casu, and Andrea
  Guazzini.
\newblock Community formation as a byproduct of a recommendation system: A
  simulation model for bubble formation in social media.
\newblock \emph{Future Internet}, 13\penalty0 (11):\penalty0 296, 2021.
\newblock \doi{10.3390/fi13110296}.

\bibitem[Bakshy et~al.(2015)Bakshy, Messing, and Adamic]{bakshy2015}
Eytan Bakshy, Solomon Messing, and Lada~A. Adamic.
\newblock Exposure to ideologically diverse news and opinion on {Facebook}.
\newblock \emph{Science}, 348\penalty0 (6239):\penalty0 1130--1132, 2015.
\newblock \doi{10.1126/science.aaa1160}.

\bibitem[Banisch et~al.(2022)Banisch, Gaisbauer, and Olbrich]{banisch2022}
Sven Banisch, Felix Gaisbauer, and Eckehard Olbrich.
\newblock Modelling spirals of silence and echo chambers by learning from the
  feedback of others.
\newblock \emph{Entropy}, 24\penalty0 (10):\penalty0 1484, 2022.
\newblock \doi{10.3390/e24101484}.

\bibitem[Barlacchi et~al.(2025)Barlacchi, Lalli, Ferragina, Giannotti, and
  Pappalardo]{barlacchi2025}
Gabriele Barlacchi, Margherita Lalli, Emanuele Ferragina, Fosca Giannotti, and
  Luca Pappalardo.
\newblock A simulation framework for studying systemic effects of feedback
  loops in recommender systems, 2025.
\newblock arXiv:2510.14857.

\bibitem[Brady et~al.(2023)Brady, Jackson, Lindström, and Crockett]{brady2023}
William~J. Brady, Joshua~Conrad Jackson, Björn Lindström, and M.~J. Crockett.
\newblock Algorithm-mediated social learning in online social networks.
\newblock \emph{Trends in Cognitive Sciences}, 27\penalty0 (10):\penalty0
  947--960, 2023.
\newblock \doi{10.1016/j.tics.2023.06.008}.

\bibitem[Burbach et~al.(2021)Burbach, Belavadi, Halbach, Plettenberg, Nakayama,
  Ziefle, and {Calero Valdez}]{burbach2021}
Laura Burbach, Poornima Belavadi, Patrick Halbach, Nils Plettenberg, Johannes
  Nakayama, Martina Ziefle, and André {Calero Valdez}.
\newblock Towards an understanding of opinion formation on the internet.
\newblock In \emph{Social Computing and Social Media: Proceedings of the 2020
  SCSM Conference}, Springer Proceedings in Complexity, pages 133--145.
  Springer, Cham, 2021.
\newblock \doi{10.1007/978-3-030-61503-1_13}.

\bibitem[Carbonell and Goldstein(1998)]{carbonell1998}
Jaime Carbonell and Jade Goldstein.
\newblock The use of {MMR}, diversity-based reranking for reordering documents
  and producing summaries.
\newblock In \emph{Proceedings of the 21st Annual International ACM SIGIR
  Conference on Research and Development in Information Retrieval}, pages
  335--336, 1998.
\newblock \doi{10.1145/290941.291025}.

\bibitem[Chaney et~al.(2018)Chaney, Stewart, and Engelhardt]{chaney2018}
Allison J.~B. Chaney, Brandon~M. Stewart, and Barbara~E. Engelhardt.
\newblock How algorithmic confounding in recommendation systems increases
  homogeneity and decreases utility.
\newblock In \emph{Proceedings of the 12th ACM Conference on Recommender
  Systems}, pages 224--232, 2018.
\newblock \doi{10.1145/3240323.3240370}.

\bibitem[Chavalarias et~al.(2024)Chavalarias, Bouchaud, and
  Panahi]{chavalarias2024}
David Chavalarias, Paul Bouchaud, and Maziyar Panahi.
\newblock Can a single line of code change society? {The} systemic risks of
  optimizing engagement in recommender systems on global information flow,
  opinion dynamics and social structures.
\newblock \emph{Journal of Artificial Societies and Social Simulation},
  27\penalty0 (1):\penalty0 9, 2024.
\newblock \doi{10.18564/jasss.5203}.

\bibitem[{Chueca Del Cerro}(2024)]{chuecadelcerro2024}
Cristina {Chueca Del Cerro}.
\newblock The power of social networks and social media's filter bubble in
  shaping polarisation: an agent-based model.
\newblock \emph{Applied Network Science}, 9\penalty0 (1):\penalty0 69, 2024.
\newblock \doi{10.1007/s41109-024-00679-3}.

\bibitem[Coppolillo et~al.(2025)Coppolillo, Mungari, Ritacco, Fabbri, Minici,
  Bonchi, and Manco]{coppolillo2025}
Erica Coppolillo, Simone Mungari, Ettore Ritacco, Francesco Fabbri, Marco
  Minici, Francesco Bonchi, and Giuseppe Manco.
\newblock {Algorithmic Drift}: A simulation framework to study the effects of
  recommender systems on user preferences.
\newblock \emph{Information Processing \& Management}, 62\penalty0
  (4):\penalty0 104125, 2025.
\newblock \doi{10.1016/j.ipm.2025.104125}.

\bibitem[Covington et~al.(2016)Covington, Adams, and Sargin]{covington2016}
Paul Covington, Jay Adams, and Emre Sargin.
\newblock Deep neural networks for {YouTube} recommendations.
\newblock In \emph{Proceedings of the 10th ACM Conference on Recommender
  Systems}, pages 191--198, 2016.
\newblock \doi{10.1145/2959100.2959190}.

\bibitem[Dean and Morgenstern(2022)]{dean2022}
Sarah Dean and Jamie Morgenstern.
\newblock Preference dynamics under personalized recommendations.
\newblock In \emph{Proceedings of the 23rd ACM Conference on Economics and
  Computation}, pages 795--816, 2022.
\newblock \doi{10.1145/3490486.3538346}.

\bibitem[Dong et~al.(2018)Dong, Zhan, Kou, Ding, and Liang]{dong2018}
Yucheng Dong, Min Zhan, Gang Kou, Zhaogang Ding, and Haiming Liang.
\newblock A survey on the fusion process in opinion dynamics.
\newblock \emph{Information Fusion}, 43:\penalty0 57--65, 2018.
\newblock \doi{10.1016/j.inffus.2017.11.009}.

\bibitem[Donkers and Ziegler(2021)]{donkers2021}
Tim Donkers and Jürgen Ziegler.
\newblock The dual echo chamber: Modeling social media polarization for
  interventional recommending.
\newblock In \emph{Fifteenth ACM Conference on Recommender Systems}, pages
  12--22, 2021.
\newblock \doi{10.1145/3460231.3474261}.

\bibitem[Douven(2026)]{douven2026}
Igor Douven.
\newblock Flooding-induced fragmentation in an adaptive bounded confidence
  model.
\newblock \emph{Physica A: Statistical Mechanics and its Applications},
  687:\penalty0 131374, 2026.
\newblock \doi{10.1016/j.physa.2026.131374}.

\bibitem[{Ferraz de Arruda} et~al.(2025){Ferraz de Arruda}, Oliveira, and
  Moreno]{ferrazdearruda2025}
Henrique {Ferraz de Arruda}, Kleber~Andrade Oliveira, and Yamir Moreno.
\newblock Dynamical opinion clusters exploration suite: Modeling social media
  opinion dynamics.
\newblock \emph{SoftwareX}, 30:\penalty0 102136, 2025.
\newblock \doi{10.1016/j.softx.2025.102136}.

\bibitem[Garapati and Chakraborty(2025)]{garapati2025}
Rajesh Garapati and Manomita Chakraborty.
\newblock Recommender systems in the digital age: a comprehensive review of
  methods, challenges, and applications.
\newblock \emph{Knowledge and Information Systems}, 67\penalty0 (8):\penalty0
  6367--6411, 2025.
\newblock \doi{10.1007/s10115-025-02453-y}.

\bibitem[Gausen et~al.(2022)Gausen, Luk, and Guo]{gausen2022}
Anna Gausen, Wayne Luk, and Ce~Guo.
\newblock Using {Agent-Based} modelling to evaluate the impact of algorithmic
  curation on social media.
\newblock \emph{Journal of Data and Information Quality}, 15\penalty0
  (1):\penalty0 1--24, 2022.
\newblock \doi{10.1145/3546915}.

\bibitem[Geschke et~al.(2019)Geschke, Lorenz, and Holtz]{geschke2019}
Daniel Geschke, Jan Lorenz, and Peter Holtz.
\newblock The triple-filter bubble: Using agent-based modelling to test a
  meta-theoretical framework for the emergence of filter bubbles and echo
  chambers.
\newblock \emph{British Journal of Social Psychology}, 58\penalty0
  (1):\penalty0 129--149, 2019.
\newblock \doi{10.1111/bjso.12286}.

\bibitem[Guess et~al.(2023)Guess, Malhotra, Pan, Barber{\'a}, Allcott,
  et~al.]{guess2023}
Andrew~M. Guess, Neil Malhotra, Jennifer Pan, Pablo Barber{\'a}, Hunt Allcott,
  et~al.
\newblock How do social media feed algorithms affect attitudes and behavior in
  an election campaign?
\newblock \emph{Science}, 381\penalty0 (6656):\penalty0 398--404, 2023.
\newblock \doi{10.1126/science.abp9364}.

\bibitem[Halevy et~al.(2022)Halevy, Canton-Ferrer, Ma, Ozertem, Pantel, Saeidi,
  Silvestri, and Stoyanov]{halevy2022}
Alon Halevy, Cristian Canton-Ferrer, Hao Ma, Umut Ozertem, Patrick Pantel,
  Marzieh Saeidi, Fabrizio Silvestri, and Ves Stoyanov.
\newblock Preserving integrity in online social networks.
\newblock \emph{Communications of the ACM}, 65\penalty0 (2):\penalty0 92--98,
  2022.
\newblock \doi{10.1145/3462671}.

\bibitem[Hastuti et~al.(2025)Hastuti, Maulana, Lawelai, and
  Suherman]{hastuti2025}
Hastuti Hastuti, Harry~Fajar Maulana, Herman Lawelai, and Ansar Suherman.
\newblock Algorithmic influence and media legitimacy: a systematic review of
  social media's impact on news production.
\newblock \emph{Frontiers in Communication}, 10:\penalty0 1667471, 2025.
\newblock \doi{10.3389/fcomm.2025.1667471}.

\bibitem[Hosseinmardi et~al.(2024)Hosseinmardi, Ghasemian, Rivera-Lanas,
  Horta~Ribeiro, West, and Watts]{hosseinmardi2024}
Homa Hosseinmardi, Amir Ghasemian, Miguel Rivera-Lanas, Manoel Horta~Ribeiro,
  Robert West, and Duncan~J. Watts.
\newblock Causally estimating the effect of {YouTube}'s recommender system
  using counterfactual bots.
\newblock \emph{Proceedings of the National Academy of Sciences}, 121\penalty0
  (8):\penalty0 e2313377121, 2024.
\newblock \doi{10.1073/pnas.2313377121}.

\bibitem[Husz{\'a}r et~al.(2022)Husz{\'a}r, Ktena, O'Brien, Belli, Schlaikjer,
  and Hardt]{huszar2022}
Ferenc Husz{\'a}r, Sofia~Ira Ktena, Conor O'Brien, Luca Belli, Andrew
  Schlaikjer, and Moritz Hardt.
\newblock Algorithmic amplification of politics on {Twitter}.
\newblock \emph{Proceedings of the National Academy of Sciences}, 119\penalty0
  (1):\penalty0 e2025334119, 2022.
\newblock \doi{10.1073/pnas.2025334119}.

\bibitem[Ie et~al.(2019)Ie, Hsu, Mladenov, Jain, Narvekar, Wang, Wu, and
  Boutilier]{ie2019}
Eugene Ie, Chih-wei Hsu, Martin Mladenov, Vihan Jain, Sanmit Narvekar, Jing
  Wang, Rui Wu, and Craig Boutilier.
\newblock {RecSim}: A configurable simulation platform for recommender systems,
  2019.
\newblock arXiv:1909.04847.

\bibitem[Ionescu et~al.(2023)Ionescu, Hannák, and Pagan]{ionescu2023}
Stefania Ionescu, Anikó Hannák, and Nicolò Pagan.
\newblock Group fairness for content creators: the role of human and
  algorithmic biases under popularity-based recommendations.
\newblock In \emph{Proceedings of the 17th ACM Conference on Recommender
  Systems}, pages 863--870, 2023.
\newblock \doi{10.1145/3604915.3608841}.

\bibitem[Jagayat and Choma(2024)]{jagayat2024}
Arvin Jagayat and Becky~L. Choma.
\newblock A primer on open-source, experimental social media simulation
  software: Opportunities for misinformation research and beyond.
\newblock \emph{Current Opinion in Psychology}, 55:\penalty0 101726, 2024.
\newblock \doi{10.1016/j.copsyc.2023.101726}.

\bibitem[Jiang et~al.(2019)Jiang, Chiappa, Lattimore, Gy{\"o}rgy, and
  Kohli]{jiang2019}
Ray Jiang, Silvia Chiappa, Tor Lattimore, Andr{\'a}s Gy{\"o}rgy, and Pushmeet
  Kohli.
\newblock Degenerate feedback loops in recommender systems.
\newblock In \emph{Proceedings of the 2019 AAAI/ACM Conference on AI, Ethics,
  and Society}, pages 383--390, 2019.
\newblock \doi{10.1145/3306618.3314288}.

\bibitem[Kalimeris et~al.(2021)Kalimeris, Bhagat, Kalyanaraman, and
  Weinsberg]{kalimeris2021}
Dimitris Kalimeris, Smriti Bhagat, Shankar Kalyanaraman, and Udi Weinsberg.
\newblock Preference amplification in recommender systems.
\newblock In \emph{Proceedings of the 27th ACM SIGKDD Conference on Knowledge
  Discovery \& Data Mining}, pages 805--815, 2021.
\newblock \doi{10.1145/3447548.3467298}.

\bibitem[Karlsson et~al.(2022)Karlsson, {Van Couvering}, and
  Lindell]{karlsson2022}
Michael Karlsson, Elizabeth {Van Couvering}, and Johan Lindell.
\newblock Publishing, sharing, and spreading online news: A case study of
  gatekeeping logics in the platform era.
\newblock \emph{Nordicom Review}, 43\penalty0 (2):\penalty0 190--213, 2022.
\newblock \doi{10.2478/nor-2022-0012}.

\bibitem[Kazil et~al.(2020)Kazil, Masad, and Crooks]{kazil2020}
Jackie Kazil, David Masad, and Andrew Crooks.
\newblock Utilizing {Python} for agent-based modeling: The {Mesa} framework.
\newblock In \emph{Social, Cultural, and Behavioral Modeling (SBP-BRiMS 2020)},
  volume 12268 of \emph{Lecture Notes in Computer Science}, pages 308--317,
  2020.
\newblock \doi{10.1007/978-3-030-61255-9_30}.

\bibitem[Keijzer et~al.(2024)Keijzer, Mäs, and Flache]{keijzer2024}
Marijn Keijzer, Michael Mäs, and Andreas Flache.
\newblock Polarization on social media: Micro-level evidence and macro-level
  implications.
\newblock \emph{Journal of Artificial Societies and Social Simulation},
  27\penalty0 (1):\penalty0 7, 2024.
\newblock \doi{10.18564/jasss.5298}.

\bibitem[Leger et~al.(2026)Leger, {San Martín}, Nuñez, and Vélez]{leger2026}
Paul Leger, Daniel {San Martín}, Diego Nuñez, and Tomás Vélez.
\newblock An agent-based model reflective architecture for social network
  sites.
\newblock \emph{Science of Computer Programming}, 252:\penalty0 103452, 2026.
\newblock \doi{10.1016/j.scico.2026.103452}.

\bibitem[Liu et~al.(2025)Liu, Hu, Savas, Baum, Berinsky, Chaney, Lucas,
  Mariman, {de Benedictis-Kessner}, Guess, Knox, and Stewart]{liu2025}
Naijia Liu, Xinlan~Emily Hu, Yasemin Savas, Matthew~A. Baum, Adam~J. Berinsky,
  Allison J.~B. Chaney, Christopher Lucas, Rei Mariman, Justin {de
  Benedictis-Kessner}, Andrew~M. Guess, Dean Knox, and Brandon~M. Stewart.
\newblock Short-term exposure to filter-bubble recommendation systems has
  limited polarization effects: Naturalistic experiments on {YouTube}.
\newblock \emph{Proceedings of the National Academy of Sciences}, 122\penalty0
  (8):\penalty0 e2318127122, 2025.
\newblock \doi{10.1073/pnas.2318127122}.

\bibitem[Liu et~al.(2022)Liu, Xi, Qin, Sun, Chen, Zhang, Zhang, and
  Tang]{liu2022rerank}
Weiwen Liu, Yunjia Xi, Jiarui Qin, Fei Sun, Bo~Chen, Weinan Zhang, Rui Zhang,
  and Ruiming Tang.
\newblock Neural re-ranking in multi-stage recommender systems: A review.
\newblock In \emph{Proceedings of the Thirty-First International Joint
  Conference on Artificial Intelligence ({IJCAI}-22)}, pages 5512--5520, 2022.
\newblock \doi{10.24963/ijcai.2022/771}.

\bibitem[Lucherini et~al.(2021)Lucherini, Sun, Winecoff, and
  Narayanan]{lucherini2021}
Eli Lucherini, Matthew Sun, Amy Winecoff, and Arvind Narayanan.
\newblock {T-RECS}: A simulation tool to study the societal impact of
  recommender systems, 2021.
\newblock arXiv:2107.08959.

\bibitem[Mansoury et~al.(2020)Mansoury, Abdollahpouri, Pechenizkiy, Mobasher,
  and Burke]{mansoury2020}
Masoud Mansoury, Himan Abdollahpouri, Mykola Pechenizkiy, Bamshad Mobasher, and
  Robin Burke.
\newblock Feedback loop and bias amplification in recommender systems.
\newblock In \emph{Proceedings of the 29th ACM International Conference on
  Information \& Knowledge Management}, pages 2145--2148, 2020.
\newblock \doi{10.1145/3340531.3412152}.

\bibitem[{Meta}(2024)]{meta2024ranking}
{Meta}.
\newblock Our approach to explaining ranking.
\newblock \url{https://transparency.meta.com/features/explaining-ranking/},
  2024.
\newblock Accessed 23 October 2026.

\bibitem[Mukherjee and Fonseca(2026)]{mukherjee2026abm}
Sumit Mukherjee and Ant{\'o}nio Fonseca.
\newblock Social media simulation: An experiment with online social media
  recommendation algorithms.
\newblock Manuscript in preparation, 2026.

\bibitem[Murdock et~al.(2023)Murdock, Carley, and Yağan]{murdock2023}
Isabel Murdock, Kathleen~M. Carley, and Osman Yağan.
\newblock An {Agent-Based} model of {Reddit} interactions and moderation.
\newblock In \emph{Proceedings of the International Conference on Advances in
  Social Networks Analysis and Mining}, pages 195--202, 2023.
\newblock \doi{10.1145/3625007.3627489}.

\bibitem[Murdock et~al.(2024)Murdock, Carley, and Yağan]{murdock2024}
Isabel Murdock, Kathleen~M. Carley, and Osman Yağan.
\newblock An agent-based model of cross-platform information diffusion and
  moderation.
\newblock \emph{Social Network Analysis and Mining}, 14\penalty0 (1):\penalty0
  145, 2024.
\newblock \doi{10.1007/s13278-024-01305-x}.

\bibitem[Muñoz et~al.(2025)Muñoz, Barba-Rojas, Díez, and
  Bellogín]{munoz2025}
Pau Muñoz, Raúl Barba-Rojas, Fernando Díez, and Alejandro Bellogín.
\newblock The role of recommendation algorithms in the formation of
  disinformation networks.
\newblock \emph{Information Processing \& Management}, 62\penalty0
  (6):\penalty0 104243, 2025.
\newblock \doi{10.1016/j.ipm.2025.104243}.

\bibitem[Oeldorf-Hirsch and Neubaum(2025)]{oeldorfhirsch2025}
Anne Oeldorf-Hirsch and German Neubaum.
\newblock What do we know about algorithmic literacy? {The} status quo and a
  research agenda for a growing field.
\newblock \emph{New Media \& Society}, 27\penalty0 (2):\penalty0 681--701,
  2025.
\newblock \doi{10.1177/14614448231182662}.

\bibitem[Orlando et~al.(2026)Orlando, {La Gatta}, Russo, and
  Moscato]{orlando2026}
Gian~Marco Orlando, Valerio {La Gatta}, Diego Russo, and Vincenzo Moscato.
\newblock Validating generative agent-based modeling in social media
  simulations through the lens of the friendship paradox.
\newblock \emph{Information Processing \& Management}, 63\penalty0
  (4):\penalty0 104636, 2026.
\newblock \doi{10.1016/j.ipm.2026.104636}.

\bibitem[Pathak et~al.(2023)Pathak, Spezzano, and Pera]{pathak2023}
Royal Pathak, Francesca Spezzano, and Maria~Soledad Pera.
\newblock Understanding the contribution of recommendation algorithms on
  misinformation recommendation and misinformation dissemination on social
  networks.
\newblock \emph{ACM Transactions on the Web}, 17\penalty0 (4):\penalty0 1--26,
  2023.
\newblock \doi{10.1145/3616088}.

\bibitem[Perra and Rocha(2019)]{perra2019}
Nicola Perra and Luis E.~C. Rocha.
\newblock Modelling opinion dynamics in the age of algorithmic personalisation.
\newblock \emph{Scientific Reports}, 9:\penalty0 7261, 2019.
\newblock \doi{10.1038/s41598-019-43830-2}.

\bibitem[Pescetelli et~al.(2022)Pescetelli, Barkoczi, and
  Cebrian]{pescetelli2022}
N.~Pescetelli, D.~Barkoczi, and M.~Cebrian.
\newblock Bots influence opinion dynamics without direct human-bot interaction:
  the mediating role of recommender systems.
\newblock \emph{Applied Network Science}, 7\penalty0 (1):\penalty0 46, 2022.
\newblock \doi{10.1007/s41109-022-00488-6}.

\bibitem[Potnis et~al.(2025)Potnis, Tahamtan, and McDonald]{potnis2025}
Devendra Potnis, Iman Tahamtan, and Luke McDonald.
\newblock Negative consequences of information gatekeeping through algorithmic
  technologies: An {Annual Review of Information Science and Technology}
  ({ARIST}) paper.
\newblock \emph{Journal of the Association for Information Science and
  Technology}, 76\penalty0 (1):\penalty0 262--288, 2025.
\newblock \doi{10.1002/asi.24955}.

\bibitem[Roy and Dutta(2022)]{roy2022}
Deepjyoti Roy and Mala Dutta.
\newblock A systematic review and research perspective on recommender systems.
\newblock \emph{Journal of Big Data}, 9\penalty0 (1):\penalty0 59, 2022.
\newblock \doi{10.1186/s40537-022-00592-5}.

\bibitem[Santos et~al.(2021)Santos, Lelkes, and Levin]{santos2021}
Fernando~P. Santos, Yphtach Lelkes, and Simon~A. Levin.
\newblock Link recommendation algorithms and dynamics of polarization in online
  social networks.
\newblock \emph{Proceedings of the National Academy of Sciences}, 118\penalty0
  (50):\penalty0 e2102141118, 2021.
\newblock \doi{10.1073/pnas.2102141118}.

\bibitem[S{\^\i}rbu et~al.(2019)S{\^\i}rbu, Pedreschi, Giannotti, and
  Kert{\'e}sz]{sirbu2019}
Alina S{\^\i}rbu, Dino Pedreschi, Fosca Giannotti, and J{\'a}nos Kert{\'e}sz.
\newblock Algorithmic bias amplifies opinion fragmentation and polarization: A
  bounded confidence model.
\newblock \emph{PLOS ONE}, 14\penalty0 (3):\penalty0 e0213246, 2019.
\newblock \doi{10.1371/journal.pone.0213246}.

\bibitem[Tiwary et~al.(2024)Tiwary, {Mohd Noah}, Fauzi, and Yee]{tiwary2024}
Neeraj Tiwary, Shahrul~Azman {Mohd Noah}, Fariza Fauzi, and Tan~Siok Yee.
\newblock A review of explainable recommender systems utilizing knowledge
  graphs and reinforcement learning.
\newblock \emph{IEEE Access}, 12:\penalty0 91999--92019, 2024.
\newblock \doi{10.1109/access.2024.3422416}.

\bibitem[{Twitter, Inc.}(2023)]{twitter2023}
{Twitter, Inc.}
\newblock the-algorithm-ml: ``for you'' heavy ranker
  (projects/home/recap/readme.md).
\newblock
  \url{https://github.com/twitter/the-algorithm-ml/blob/main/projects/home/recap/README.md},
  2023.
\newblock Engagement weights as of 5 April 2023: favorite 0.5, retweet 1.0,
  reply 13.5, negative feedback $-74$, report $-369$.

\bibitem[Valensise et~al.(2023)Valensise, Cinelli, and
  Quattrociocchi]{valensise2023}
Carlo~M. Valensise, Matteo Cinelli, and Walter Quattrociocchi.
\newblock The drivers of online polarization: Fitting models to data.
\newblock \emph{Information Sciences}, 642:\penalty0 119152, 2023.
\newblock \doi{10.1016/j.ins.2023.119152}.

\bibitem[Voinea(2025)]{voinea2025}
Dan~Valeriu Voinea.
\newblock Reconceptualizing gatekeeping in the age of artificial intelligence:
  A theoretical exploration of artificial intelligence-driven news curation and
  automated journalism.
\newblock \emph{Journalism and Media}, 6\penalty0 (2):\penalty0 68, 2025.
\newblock \doi{10.3390/journalmedia6020068}.

\bibitem[Zareer and Selmic(2026)]{zareer2026}
Mohamed Zareer and Rastko~R. Selmic.
\newblock A survey on opinion dynamics in social media networks: Analysis,
  simulation, and control.
\newblock \emph{IEEE Transactions on Computational Social Systems}, 13\penalty0
  (2):\penalty0 2626--2660, 2026.
\newblock \doi{10.1109/tcss.2025.3622498}.

\bibitem[Zhang et~al.(2025)Zhang, Li, Gu, Zhang, Lu, Shang, and
  Gu]{zhang2025recosim}
Guangping Zhang, Dongsheng Li, Hansu Gu, Peng Zhang, Tun Lu, Li~Shang, and Ning
  Gu.
\newblock {RECOSIM}: A universal, accurate, and scalable simulation framework
  for online community recommendations.
\newblock \emph{ACM Transactions on Information Systems}, 44\penalty0
  (1):\penalty0 1--42, 2025.
\newblock \doi{10.1145/3768342}.

\bibitem[Zheng and Tang(2026)]{zheng2026}
Wenzhen Zheng and Xijin Tang.
\newblock Simulating public opinion propagation on social media using large
  language model-based agents.
\newblock \emph{Journal of Systems Science and Systems Engineering}, 2026.
\newblock \doi{10.1007/s11518-026-5726-8}.
\newblock Published online 14 April 2026.

\end{thebibliography}

\end{document}